\documentclass[10pt, twocolumn]{article}

\usepackage{lipsum}
\usepackage{abstract}
\usepackage{eurosym}
\usepackage{graphicx}
\usepackage{amsmath}
\usepackage{csvsimple}
\usepackage{booktabs}
\usepackage{float}
\usepackage[utf8]{inputenc}
\usepackage[T1]{fontenc}
\usepackage[justification=raggedright]{caption}
\usepackage{threeparttable}
\usepackage[authoryear]{natbib}
\usepackage{url}
\title{\raggedright \bf \Large Combining ABC and XYZ Analysis to Prioritise CO$_2$ Reduction in Municipal Procurement: Concept
and Initial Implementation in Two Austrian Municipalities}

\author{ \small
\begin{tabular}{@{}l}
  \textbf{Robert Sposato}$^{\mathrm{a},*}$, \textbf{Wilfried Elmenreich}$^{\mathrm{a}}$, \textbf{Anja Adamitsch}$^{\mathrm{a}}$, \textbf{Stefan Hohnwald}$^{\mathrm{a}}$, \\
  \textbf{Michael Has}$^{\mathrm{b}}$, and \textbf{Renate H{\"u}bner}$^{\mathrm{c}}$ \\
  $^{\mathrm{a}}$Department of Networked and Embedded Systems, University of Klagenfurt, Austria\\
  $^{\mathrm{b}}$Institut d'Ing{\'e}nierie et de Management, Grenoble, France\\
  $^{\mathrm{c}}$Department of Educational Science, University of Klagenfurt, Austria\\
  $^{*}$Corresponding author: Robert Sposato, \texttt{robert.sposato@aau.at}\\
\end{tabular}
}

\date{}
\begin{document}

\twocolumn[
  \maketitle
  \hrule
  \begin{abstract}
    \noindent \textbf{Abstract:} This paper analyses the CO$_2$ emissions from public procurement in small municipalities
in southern Austria to contribute to the development of strategies to reduce the environmental
footprint based on the municipal accounting data. We investigate whether an indicator such as CO$_2$
equivalents can help develop procurement strategies that reduce the climate impact of public
procurement. The analysis is based on the purchase records of two municipalities in the climate and energy model region and climate change adaptation model region (KEM/KLAR!) Carnica Rosental (2018-2022) for durable goods and consumables. To assess
climate impacts, a structured analysis of CO$_2$ equivalents was performed, followed by ABC and XYZ
analyses to identify key emission sources and potential reductions that could be quickly
implemented. This paper presents the concept and an initial implementation of this approach. The
first results illustrate how the combination of ABC and XYZ analyses points to the goods that
deserve attention first, and show that the estimated emissions of both municipalities are concentrated
in very few categories of goods. In municipality A, flocculants and de-icing salt cause about 81\% of the
estimated CO$_2$ equivalents of consumables; in municipality B, de-icing salt causes about 83\%. The approach can help make targeted adjustments in the procurement
process and serves as a model for other regions. Future work can extend it with product-specific
emission factors, recorded quantities and further municipalities.

    \vspace{\baselineskip}

  \end{abstract}
  \vspace{.5\baselineskip}
  \hrule
  \vspace{\baselineskip}
]

\section{Introduction and motivation}

Municipal procurement consists of a large number of small purchases, and it is not obvious which
ones are important for the CO$_2$ balance of the municipality. This paper analyses the estimated CO$_2$
equivalents of the purchase records of two municipalities to find the goods that deserve attention
first when developing procurement strategies. The goods are divided into durable goods (multiple use
possible) and consumables (single use). Durable goods are of particular interest, as longer use
reduces emissions per year of use.

This paper is a conceptual contribution with an initial implementation. Its main contribution is the
combination of ABC and XYZ analyses on estimated CO$_2$ equivalents of municipal purchases and the
way the analyses are defined and visualised. The implementation shown here is a first version based
on emission factors from the ecoinvent database and on masses estimated from the booking data. The
results are intended to illustrate the concept and not as a final inventory.

The paper is structured as follows: Section~\ref{sec:related} summarises the related work.
Section~\ref{sec:method} describes the data, the estimation of CO$_2$ values and the ABC and XYZ
analyses. Section~\ref{sec:results} presents the results, including a sensitivity analysis.
Section~\ref{sec:discussion} discusses the implications for municipal procurement, the limitations
and possible extensions, and Section~\ref{sec:conclusion} concludes.

\section{Related work}\label{sec:related}

\subsection{ABC and XYZ analysis in sustainability-oriented inventory management}

ABC analysis of expenditures is a long-established tool in purchasing and material management, and
ABC-XYZ analysis is standard in inventory control. The combination of such classifications with
ecological criteria is less common, but of increasing interest in sustainability research.
\citet{miklautsch2023novel} for example combine ABC and XYZ classes with
the CO$_2$ reduction costs of shifting freight from road to rail in two manufacturing companies. Their
topic is logistics measures, not the emissions of the purchased goods. 

The study by \citet{hanafi2019toward} examines the application of ABC analysis in a
green inventory management context and shows that prioritising A-category items helps reduce excess
inventory, reduce costs and minimise waste. Their findings highlight the potential for integrating
traditional stock classification techniques with sustainability goals.

In addition, \citet{scholz2012integration} showed that integrating demand
forecasts into ABC-XYZ analyses in industrial supply management improves classification accuracy
compared to using historical consumption data and enables more effective inventory and procurement
decisions. While this work does not deal directly with sustainability, its methodological
improvements are of great importance for future environmental enhancements of ABC-XYZ systems.

To the best of our knowledge, ABC and XYZ analyses in the literature have not been applied to the estimated
CO$_2$ equivalents of the individual purchase records of a municipality or other public buyer.

\subsection{Green public procurement and carbon footprint case studies}

In parallel, several studies have examined the role of Green Public Procurement (GPP) in reducing
CO$_2$ emissions through specific procurement strategies. \citet{alvarez2015carbon}
assessed the carbon footprint of outsourced maintenance services in Spain and highlighted the
potential of GPP to stimulate eco-innovation by integrating carbon footprint criteria into tendering
processes.

\citet{Kjellberg2024} investigated how alternative food procurement strategies in a
Swedish municipality could reduce greenhouse gas emissions and found that relatively small adjustments
in meat purchasing policies could achieve significant emissions reductions while highlighting
institutional and cultural barriers to implementation.

\citet{cerutti2016carbon} analysed the climate impacts of three public food
procurement policies in Turin, Italy, and showed that most emissions occur in the production phase
and that interventions targeting this phase offer the greatest potential for emissions reductions.
Their study also highlights that changes in delivery and urban distribution have limited or mixed
effects.

The above studies concern individual product groups such as food or maintenance services. A second
line of work estimates the carbon footprint of entire public organisations based on their financial
accounts and purchasing data. \citet{larsen2010implementing} use municipal
accounts to calculate the carbon footprint of Norwegian municipalities. \citet{stridsland2023hybrid} and \citet{herth2023quantifying} combine accounting data
with input-output models to estimate the emissions of two universities, and \citet{lau2024carbon} apply a hybrid method to a Dutch academic hospital to identify driving
activities and departments. \citet{sawant2025heuristic} propose a heuristic framework
that highlights the few purchased products that dominate the scope~3 emissions of a large
organisation. For the public sector in particular, \citet{duddell2023scope3} surveyed
Scottish public bodies, including councils, on their scope~3 procurement emissions and describe an
expenditure-based screening to identify emissions hotspots. \citet{essouid2026scope3}
review 54 case studies that assess scope~3 emissions of organizational procurement. These studies
prioritise by categories, departments or cumulative shares. None of them, to our knowledge, classifies purchased goods
according to emissions (ABC) and regularity of purchase (XYZ), which is the combination examined
here.

\section{Methodology}\label{sec:method}

The CO$_2$ equivalence analysis of the two data sets provided was divided into specific steps:

\begin{description}
    \item [Pre-processing data] Fix issues in the given data set
    \item [Grouping of goods] into generalised goods groups
    \item [Evaluation of CO$_2$ equivalence] per goods group
    \item [Application of ABC analysis] to find goods with the most CO$_2$ equivalence
    \item [Application of XYZ analysis] to find candidates for rapid change
\end{description}

\subsection{Data and study area}

The data was collected in collaboration with the Climate and Energy Model Region and Climate Change Adaptation Model Region (KEM/KLAR!) Carnica Rosental. The two pilot municipalities differ greatly: Municipality A is a small town with primary
school and industry and is surrounded by rural areas. Municipality B is a village spread
over small hills, dominated by two factors: on the one hand agricultural structures and on the other
a large part of the inhabitants who commute to the nearby town to work, education, shopping, medical
care and so on. The data includes bookings of low value assets for the years 2018-2022: 7,401
bookings of Municipality A and 1,862 bookings of Municipality B. They include the booking text, the
amount and, where available, the quantity. The 7,326 bookings of municipality A and 1,801 bookings of municipality B with a
positive amount are the expenses analysed in this paper\footnote{For the negative bookings present in
the data of the municipalities, the following approach was chosen: a credit note for a good reduces
the mass of its goods category by the credited amount times the category's mean mass per euro of
purchases. Credits for subsidies, cost reimbursements, income and internal reallocations are not
purchases and were excluded. This includes the cash receipts of municipality B for water meters that
it bought and passed on to third parties, such as local water cooperatives.}.

\subsection{Pre-processing: fixing issues in the given data set}\label{sec:preproc}
Municipalities A and B shared Excel spreadsheets with their low-value assets. First, we expanded
these spreadsheets by a column that assigns each booking to durable goods (multiple use possible),
consumables (single use) or fuels. Fuels are petrol and diesel, in municipality A also heating oil
and wood pellets, and AdBlue, the urea solution used in diesel engines. Lubricating and hydraulic
oils and antifreeze were assigned to the fuels as operating fluids. Fuels and operating fluids are not
part of the analysis: the vehicles, machines and heating systems that use them have already been
bought, and their consumption cannot be changed by the choice of goods in procurement.

The emission factors are given per kilogram of goods, so a mass was needed for each purchase. The
ledgers contain booking texts and amounts, but no masses and no delivery notes. The published data
sets contain mass estimates of the research team for part of the bookings. In municipality B, they
mostly result from the number of items stated in the booking text and a weight per item, which was
researched for the goods or obtained from the municipality. In municipality A, they mostly result
from the amount and one price per kilogram for the whole goods category.

The mass of each booking of a goods category with an emission factor was determined in three steps.
First, a mass stated in the booking text, such as the tonnage of a salt delivery, was always used.
Second, the other mass estimates of the data sets were checked against a plausible range of the price
per kilogram of their category and kept when the price per kilogram they imply lies within this
range. The ranges come from the prices and weights of typical products on the product pages of
Austrian online shops and, where these state no weight, of German shops or manufacturers' data sheets
(166 products for 58 categories; list in the code repository). Each range spans the lowest to the
highest of these net prices, extended by a factor of 1.5 on both sides to allow for quantity discounts
and differences between products (Table~\ref{tab:factors}). For grit, gravel and macadam, which are
delivered in bulk, the lower end comes from the tonnage bookings of grit in municipality B. Third, all
remaining bookings, those whose estimate implies an implausible price per kilogram and those without a
mass, were given the amount divided by a price per kilogram of the category. This price comes, in this
order, from bookings of the category that state their quantity, from the category's own plausible
bookings when these are at least three and account for at least a quarter of its expenditure, and
otherwise from the median of the shop products. Bookings that state their quantity exist for three
goods: de-icing salt delivered in bulk (tonnage bookings of municipality B, about 0.14~EUR per kg),
flocculants delivered in bulk (container bookings of municipality A, 1,050~kg at about 2.3~EUR per kg)
and calcium chloride granulate (buckets of 21~kg, 2.60~EUR per kg). For 21 small categories, such as
keys, labels and adhesives, no product page states both price and weight, so their range was
estimated; together they cause less than 1\% of the CO$_2$ equivalents of any group. All masses except the stated ones are estimates, because
the delivered quantities are not recorded.

Bookings with descriptions too vague for a CO$_2$ equivalence analysis, such as \textit{presents} or
\textit{various articles for daily use}, and bookings without a goods category with an emission
factor, such as services, were not part of the CO$_2$ analysis. Some bookings list several goods in
one line with a single amount (e.g. \textit{larch wood, screws}). These bookings were also excluded
from the CO$_2$ analysis. A booking text lists several goods when a comma, plus, semicolon, ``u.''
or ``und'' outside parentheses separates two goods; decimal commas, a leading vendor name and parts
that only state a quantity, format, colour or fee do not count.

\begin{figure}
    \includegraphics[width=8cm]{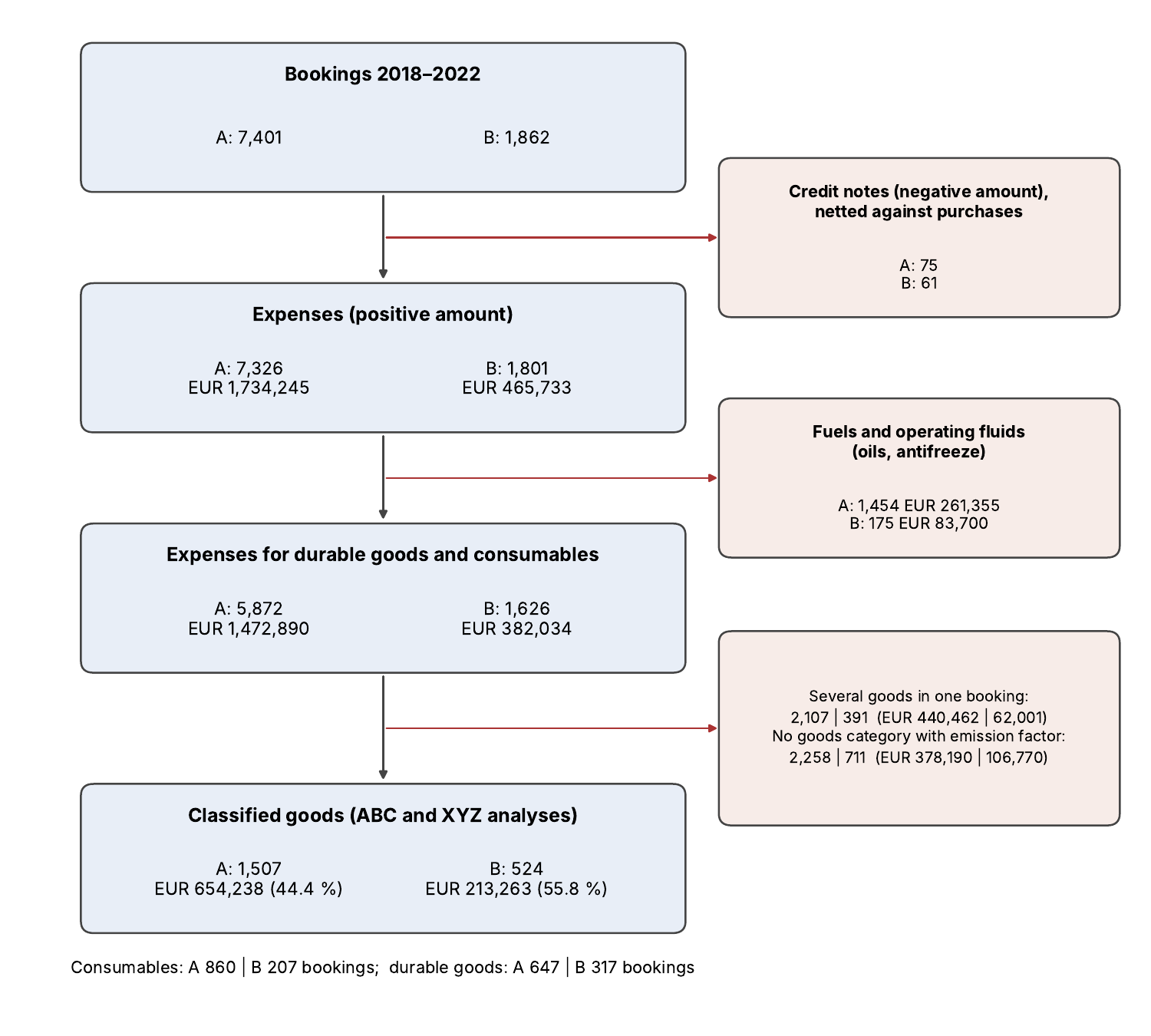}
    \caption{Bookings from the ledgers to the classified goods, municipalities A and B, 2018-2022 (number of bookings and expenditure).}
    \label{fig:flow}
\end{figure}

Figure~\ref{fig:flow} shows how many bookings remain after each step. In municipality A, the 7,326
expenses comprise 1,454 bookings of fuels and operating fluids and 5,872 bookings for durable goods
and consumables with EUR 1,472,890. Of these, 2,107 bookings list several goods (EUR 440,462, 29.9\%
of this expenditure) and 2,258 have no goods category with an emission factor (EUR 378,190, 25.7\%).
The remaining 1,507 bookings (EUR 654,238, 44.4\%) enter the ABC and XYZ analyses: 860 bookings of
consumables and 647 of durable goods. In municipality B, 391 of the 1,626 bookings for goods (EUR
382,034) list several goods (EUR 62,001, 16.2\%), 711 have no goods category with an emission factor
(EUR 106,770, 27.9\%), and 524 bookings (EUR 213,263, 55.8\%) enter the analyses: 207 of consumables
and 317 of durable goods.

\subsection{Grouping of goods into generalised goods groups}
\begin{figure}
    \includegraphics[width=8cm]{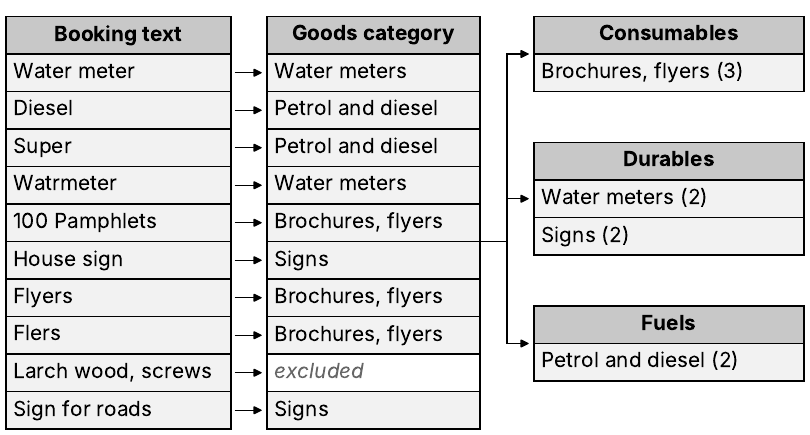}
    \caption{Grouping of booking texts into goods categories and groups. Numbers in brackets are bookings per category.}
    \label{fig:split}
\end{figure}

For the automated analysis of Excel tables from municipalities A and B, a custom software with Python
as a programming language was developed. This tailor-made program took the two Excel tables of pilot
municipalities A and B as input and thus enabled the systematic processing of the data. A key challenge
was the inconsistent presentation of goods in the tables, such as the use of synonyms and colloquial
terms for the same type of goods or spelling errors. In order to provide a uniform basis for further
investigations, the program used a text-based grouping algorithm to sort the entries into specific
and consistent goods categories (Figure~\ref{fig:split}).

\noindent

\subsection{Emission factors}\label{sec:co2values}

The emission factor of each goods category was taken from the life cycle inventory database
ecoinvent 3.8 (cut-off system model, IPCC 2013 GWP100, cradle-to-gate) \citep{wernet2016ecoinvent}.
It is given in kg CO$_2$ equivalents (CO$_2$e) per kg of goods, and one factor applies to all
articles of a category. The emissions of a booking are its mass times the factor of its category,
and the emissions of a category are the sum over its bookings.

Each goods category was mapped to a market activity of ecoinvent for Europe (RER) or, where none
exists, to the global (GLO) or rest-of-world (RoW) market. For manufactured goods, the material was
combined with one processing activity, for example steel with metal working for snow chains, shelves
and barriers. Goods without a data set of their own, such as water meters, lamps or tires, were
modelled as the mass-weighted sum of their main components with an assumed composition; a tire, for
example, as synthetic rubber, carbon black and steel. These compositions are not taken from
manufacturers' bills of materials, so the factors of composite goods are estimates of the order of
magnitude. Where ecoinvent 3.8 has no data set for a material or product, the closest available
activity was used as a proxy. For diluted products such as disinfectants, the factor of the active
substance was applied to its assumed share. Only municipality A buys flocculants. Part of its booking texts name
polyaluminium hydroxide chloride, aluminium chloride or iron(II) chloride, the others give no product
type; the factor of polyaluminium chloride was used for all of them. Table~\ref{tab:factors} lists the factors and price ranges of the 14 categories that are in CO$_2$
class A or B in at least one group of goods.
The full table with the ecoinvent activities behind each value is published with the analysis
code\footnote{\url{https://github.com/smartgrids-aau/Greenprocure-Austria-Analyzer}}, and the
procurement data in a separate data
repository\footnote{\url{https://github.com/smartgrids-aau/Greenprocure-Austria-Dataset}}.

Each factor has a plausible range, which is used in the sensitivity analysis. Its ends come from
alternative ecoinvent activities for the same good or, for composite goods, from a change of the main
component's share by 20\%. For example, the lower end for steel goods is the material without
processing, and the ends for the flocculant are iron(III) chloride and an organic polymer
(Table~\ref{tab:factors}).

While these assumptions are simplified, they serve as a practical basis for identifying major
emission contributors and formulating strategies for more climate-conscious procurement practices.

\begin{table*}[!t]
\centering
\small
\caption{Emission factors and prices per kilogram of the goods categories in CO$_2$ class A or B in at least one group (reference run); all categories are listed in the code repository. Factor: reference value and plausible range in kg CO$_2$e per kg (ecoinvent 3.8, cut-off, IPCC 2013 GWP100, cradle-to-gate). Price: plausible range in EUR per kg (net) from shop products, for de-icing salt from the tonnage bookings of municipality B; used to check and estimate the masses.}
\label{tab:factors}
\setlength{\tabcolsep}{4pt}
\begin{tabular}{p{3.3cm}p{2.5cm}p{6.6cm}p{2.3cm}}
\hline
Category & Factor (range) & Basis & Price (EUR/kg) \\
\hline
Water meters & 5.6 (5.2--7.3) & components of a mechanical meter, assumed composition & 17--88 \\
Signs & 17.9 (4.0--17.9) & wrought aluminium + metal working & 13--144 \\
Manhole covers & 1.8 & cast iron & 1.1--7.2 \\
Snow chains, shelves, barriers & 4.0 (2.0--4.3) & low-alloyed steel + metal working & 10--26, 1.8--8.9, 2.7--34 \\
Lamps & 14.0 (11.3--19.3) & components of an LED lamp, assumed composition & 17--333 \\
Rechargeable batteries & 19.5 (11.0--27.9) & components of NiMH cells, assumed composition & 51--114 \\
Books & 2.6 (0.9--2.9) & printed paper & 9.7--25 \\
Tires & 3.0 (2.4--3.5) & synthetic rubber, carbon black, steel & 4.2--16 \\
Hoses & 4.0 (2.8--4.1) & polyester jacket and rubber lining & 5.3--29 \\
Jackets & 15.1 (7.8--18.1) & polyester/cotton fabric, assumed composition & 14--483 \\
De-icing salt & 0.27 (0.12--0.72) & sodium chloride & 0.11--0.24 (bulk) \\
Flocculants & 1.76 (0.44--3.28) & polyaluminium chloride & 0.53--14 \\
\hline
\end{tabular}
\end{table*}

\subsection{Application of ABC analysis}

The Pareto principle suggests that a small proportion of causes is often responsible for a majority
of effects. Applied to procurement, a few goods may cause most of the emissions. The ABC analysis was
used to find these goods. It was carried out twice for each group of goods: once on the CO$_2$
equivalents and once on the expenditure of the goods categories over the time frame. Both analyses
consist of the same steps.

First, the goods categories were ranked by their CO$_2$ equivalents (or expenditure) in descending
order, and the cumulative share of the total was calculated.

Second, the cumulative share was divided into three classes A, B and C by two thresholds. The
thresholds follow from two conditions. The shares $A$, $B$ and $C$ of the three classes add up to
100\%,

\begin{equation} \label{eq:ABC}
    A + B + C = 1~~~ with~ A>0, B>0, C>0
\end{equation}

and the ratio of class A to B is the same as that of B to C:

\begin{equation}
    \frac{A}{B} = \frac{B}{C}
\end{equation}

Solving the above equation for C:

\begin{equation} \label{eq:BandC}
    C = \frac{B^2}{A}
\end{equation}

Using Equation~\ref{eq:BandC} to replace C in Equation~\ref{eq:ABC} results in:

\begin{equation}
    A + B + \frac{B^2}{A} = 1
\end{equation}
\begin{equation} \label{eq:quad}
     B^2 +AB + A^2 - A= 0
\end{equation}

Solving for B

\begin{equation}
    B_{1,2} = -\frac{A}{2} \pm \sqrt{\left(\frac{A}{2}\right)^2 - A^2 + A}
\end{equation}

Since $B>0$ (Eq.~\ref{eq:ABC}), the valid solution for B is
\begin{equation}
    B = -\frac{A}{2} + \sqrt{\left(\frac{A}{2}\right)^2 - A^2 + A}
\end{equation}

Since the system of equations is underdetermined, A can be freely chosen between 0.0 and 1.0, while
B and C follow from it. We chose A = 0.5, which gives B = 0.309 and C = 0.191. The thresholds are
therefore 50\% and 80.9\% of the cumulative share, and classes A and B together cover 80.9\%, which
is close to the frequently cited 80:20 split of the Pareto principle. Each category was assigned to a
class according to the share of the categories ranked before it:

\begin{itemize}
\item Class A: the share of the categories before it is below 50\%. These are the categories with the
highest emissions, which together account for the first 50\% of the total.
\item Class B: the share is below 80.9\%. These categories account for the following 30.9\% of the total.
\item Class C: all other categories, which make up the last 19.1\% of the total.
\end{itemize}

A category that crosses a threshold therefore belongs to the higher class. The proportion of
categories in class A is not pre-defined, but is an empirical result: the smaller it is, the greater
the concentration of emissions.

Class A means \textit{very important}, B \textit{somewhat relevant} and C \textit{mostly irrelevant}.
Every category has a class for CO$_2$ equivalents and a class for expenditure, referred to below as
CO$_2$ class and expenditure class. Their combination shows which goods matter for emissions, for
cost, or for both.

\subsection{Application of XYZ analysis}

XYZ analysis, also commonly used in materials management, estimates how predictable the purchases
of a good are: goods can be categorised depending on how regularly a good is
acquired with relatively the same amount each time (category X, very predictable) up to being
acquired at a very irregular interval or amount (category Z).

With the help of the XYZ analysis, we identified goods for which changes in acquisition and thus a
reduction in CO$_2$ equivalence can be made soon, as the next acquisition can be expected soon
(category X).

However, unlike the ABC analysis (category C \textit{mostly irrelevant}), category Z does not mean
irrelevance, but only irregularity, which means that a category Z goods group, which can be
purchased only once a year but with a high one-off volume, can still be worth investigating and
planning when the next large-volume acquisition takes place.\\
\noindent
The XYZ categories for expenditures were calculated from yearly values because municipal budgets
are planned per year and the monthly values are too unequal for fixed thresholds. They were calculated
as follows:\\

Calculation of total expenditure by adding all expenditure of this good over all years in the time
frame

\begin{equation}
    SumCost(good) = \sum_{year=1}^{\#years} good(year)_{Cost}
\end{equation}

The average annual expenditure for a good is the total expenditure for that good divided
by the total number of years in the time frame; years without purchase count as zero.

\begin{equation}
    AvgCost(good) = \frac{SumCost(good)}{\#Years}
\end{equation}

The coefficient of variation for a good is the (sample) standard deviation of the annual
expenditure for that good divided by the average annual expenditure for that good.

\begin{equation}
    CV(good) = \frac{StdCost(good)}{AvgCost(good)}
\end{equation}

An XYZ category was assigned using fixed coefficient of variation thresholds.

\begin{equation}
    XYZCategory(good) =
    \begin{cases}
        X, & CV(good) \leq 0.5 \\
        Y, & 0.5 < CV(good) \leq 1.0 \\
        Z, & \text{otherwise}
    \end{cases}
\end{equation}

This means that the goods with a low coefficient of variation and thus a relatively high regularity
per year were classified in category X, while the goods with a high coefficient of variation, which
means a higher irregularity, were classified in category Z. Since the time frame is five years, each
coefficient of variation rests on five values and is a rough measure of regularity.

XYZ categorisation for CO$_2$ equivalence per goods group was carried out analogously, but using
CO$_2$ equivalence amount values instead of expenditures.

\subsection{Heatmaps}\label{sec:heatmaps}

For each municipality and each of the two groups of goods, durable goods and consumables, two
heatmaps show the number of goods categories per combination of classes. Both have the CO$_2$ class on
the vertical axis, with class A at the top. The left heatmap combines it with the expenditure class,
with class A on the left. Its top right corner (CO$_2$ class A or B, expenditure class C) contains the
cheap goods with high emissions, and its bottom left corner (CO$_2$ class C, expenditure class A) the
expensive goods with low emissions. The right heatmap combines the CO$_2$ class with the XYZ class of
the regularity of the CO$_2$ equivalents, with class X on the left. Its top left corner (CO$_2$ class A
or B, regularity class X) contains the goods with high emissions that are bought regularly; these are
candidates for a rapid change in the procurement strategy. Goods in CO$_2$ class A and goods in the
top right corner of the left heatmap or the top left corner of the right heatmap are therefore the
first to be considered.

\subsection{Sensitivity analysis}\label{sec:sensmethod}

The analysis was repeated in two further runs to show how far the classes depend on the main
uncertainties. Both runs change all goods categories at once. The low run uses the lower end of the
plausible range of every emission factor (Table~\ref{tab:factors}) and prices per kilogram 1.5 times
higher for all masses that were derived from a price, which gives less mass. The high run uses the
upper end of the factors and prices 1.5 times lower. Masses stated in the booking texts are the same in
all runs. The comparison shows which categories change their CO$_2$ class and which move into or out
of the corners of interest of the heatmaps. All other results refer to the reference run, with the
reference emission factors and prices.

\section{Results and interpretation}\label{sec:results}

\begin{figure*}[!t]
    \centering
    \includegraphics[width=0.38\textwidth]{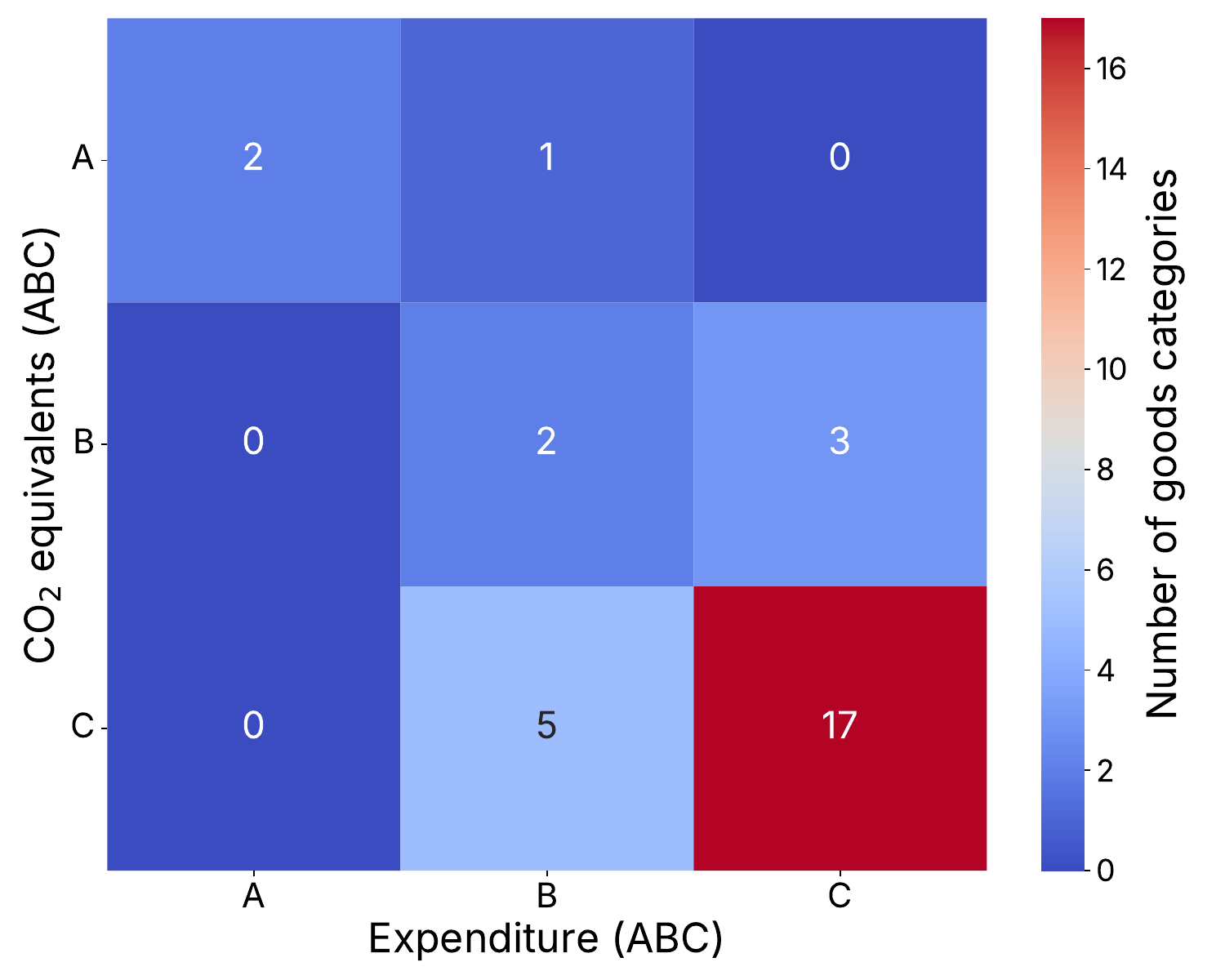}\hfill
    \includegraphics[width=0.38\textwidth]{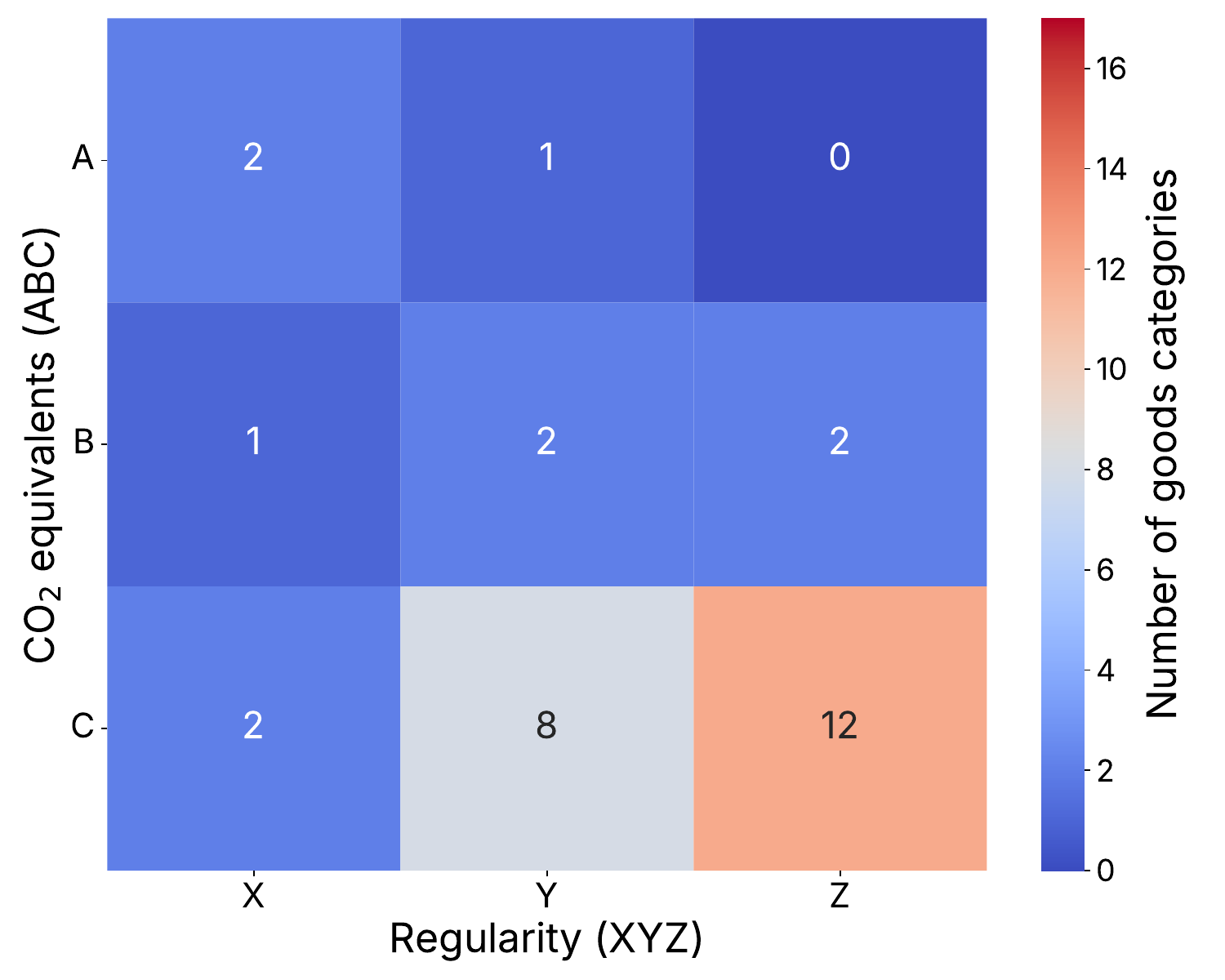}
    \caption{\small Municipality A, durable goods, 2018-2022. Left: number of goods categories per ABC class of CO$_2$ equivalents (rows) and ABC class of expenditures (columns). Right: number of goods categories per ABC class of CO$_2$ equivalents (rows) and XYZ class of regularity (columns).}
    \label{fig:HM_A_G}
\end{figure*}

\begin{figure*}[!t]
    \centering
    \includegraphics[width=0.38\textwidth]{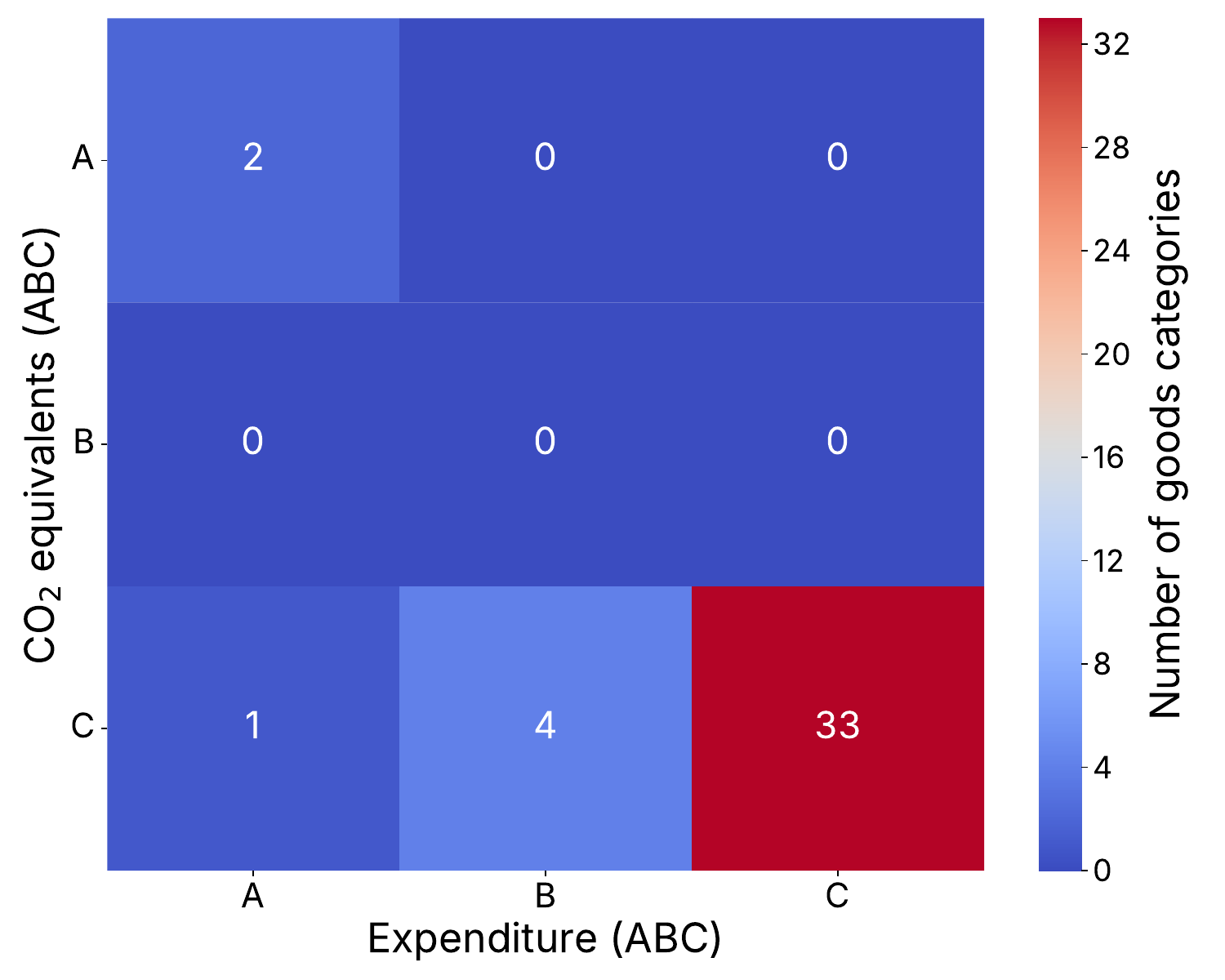}\hfill
    \includegraphics[width=0.38\textwidth]{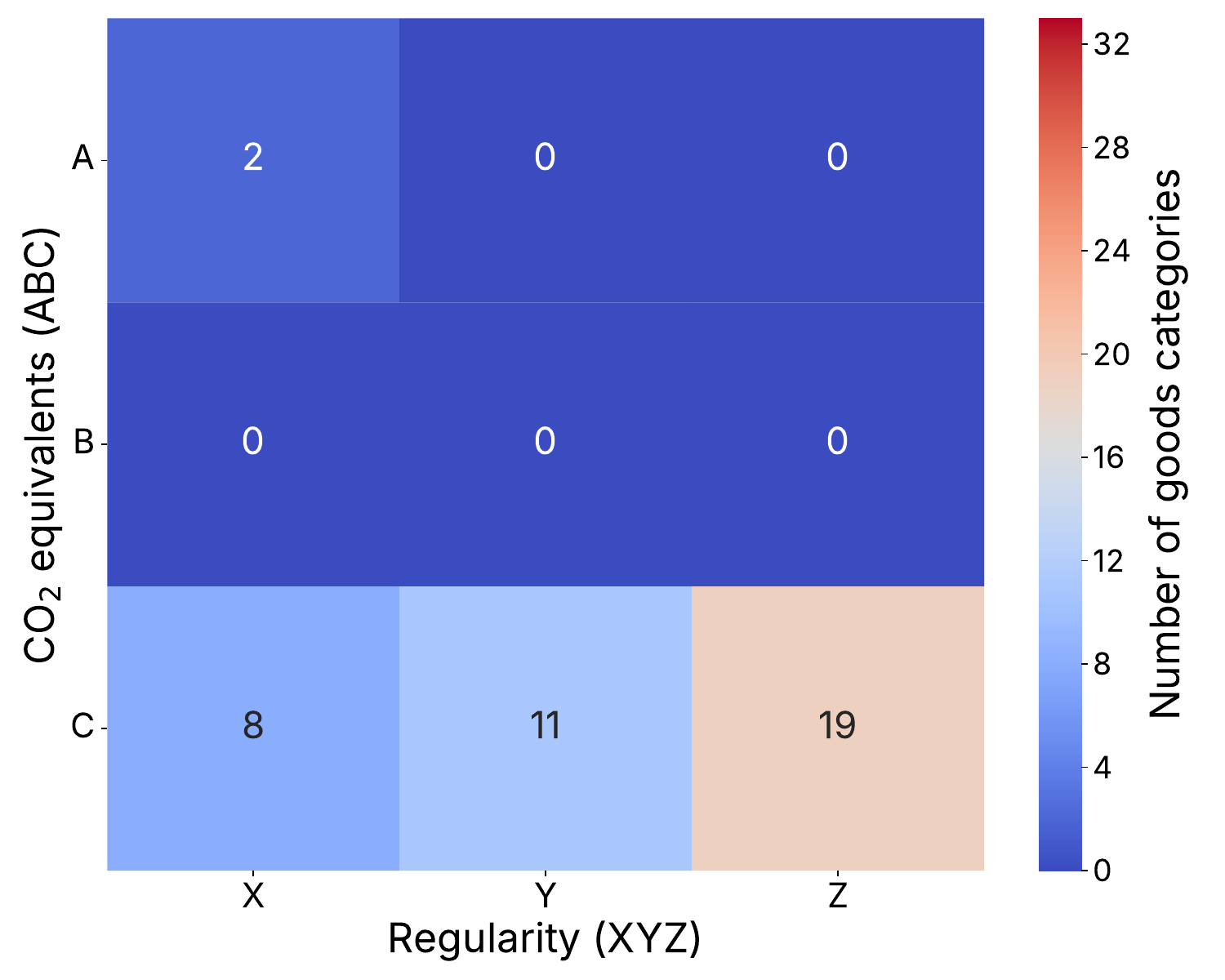}
    \caption{\small Municipality A, consumables, 2018-2022. Left: number of goods categories per ABC class of CO$_2$ equivalents (rows) and ABC class of expenditures (columns). Right: number of goods categories per ABC class of CO$_2$ equivalents (rows) and XYZ class of regularity (columns).}
    \label{fig:HM_A_V}
\end{figure*}

\subsection{Classification of goods}\label{sec:eval}

The estimated emissions of the classified goods are highly concentrated. In each of the four groups,
one to three of the 23 to 40 goods categories form CO$_2$ class A and together cause between about
52\% (durable goods of municipality B) and 83\% (consumables of municipality B) of the group's estimated CO$_2$ equivalents.
Percentages below are shares of the estimated CO$_2$ equivalents of the group unless stated otherwise,
and masses are given in t CO$_2$e.

\textbf{Municipality A:}\\

\begin{itemize}
\item \textbf{Durable goods:}\\
The 30 categories of durable goods cause about 40.2~t CO$_2$e. Water meters (about 22\%, 8.7~t
CO$_2$e), signs (about 19\%, 7.7~t CO$_2$e) and manhole covers (about 16\%, 6.4~t CO$_2$e) form
CO$_2$ class A and together cause about 57\% of the group's CO$_2$ equivalents with about 57\% of its
expenditure (Figure~\ref{fig:HM_A_G}). Water meters and signs are also in expenditure class A and are
bought regularly (regularity class X); manhole covers are in expenditure class B and regularity class
Y. The top right corner of the left heatmap holds three categories of CO$_2$ class B and expenditure
class C: shelves (about 8\%, 3.3~t CO$_2$e), rechargeable batteries (about 4\%, 1.7~t CO$_2$e) and
barriers (about 4\%, 1.6~t CO$_2$e). Together they cause about 17\% of the group's CO$_2$ equivalents
with about 6\% of its expenditure. The top left corner of the right heatmap holds water meters, signs
and rechargeable batteries, which together cause about 45\% of the group's CO$_2$ equivalents. The
bottom left corner of the left heatmap is empty.\\

\item \textbf{Consumables:}\\
The 40 categories of consumables cause about 280.3~t CO$_2$e. Flocculants (about 42\%, 116.6~t
CO$_2$e) and de-icing salt (about 39\%, 110.4~t CO$_2$e) form CO$_2$ class A and together cause about
81\% of the group's CO$_2$ equivalents with about 47\% of its expenditure (Figure~\ref{fig:HM_A_V}).
Both are in expenditure class A and regularity class X and form the top left corner of the right
heatmap. Since they cause more than 80.9\% of the group's CO$_2$ equivalents, CO$_2$ class B is empty;
the next category, grit (about 5\%, 13.9~t CO$_2$e), is in CO$_2$ class C. The top right corner of the left
heatmap is empty: no cheap category has high emissions. Its bottom left corner holds plants and
potting soil, which account for about 13\% of the group's expenditure but only about 4\% of its
CO$_2$ equivalents (11.3~t CO$_2$e). Flocculants remain in CO$_2$ class A in all runs, but their share
depends on the assumed type of flocculant (Table~\ref{tab:sens}).
\end{itemize}

\begin{figure*}[!t]
    \centering
    \includegraphics[width=0.38\textwidth]{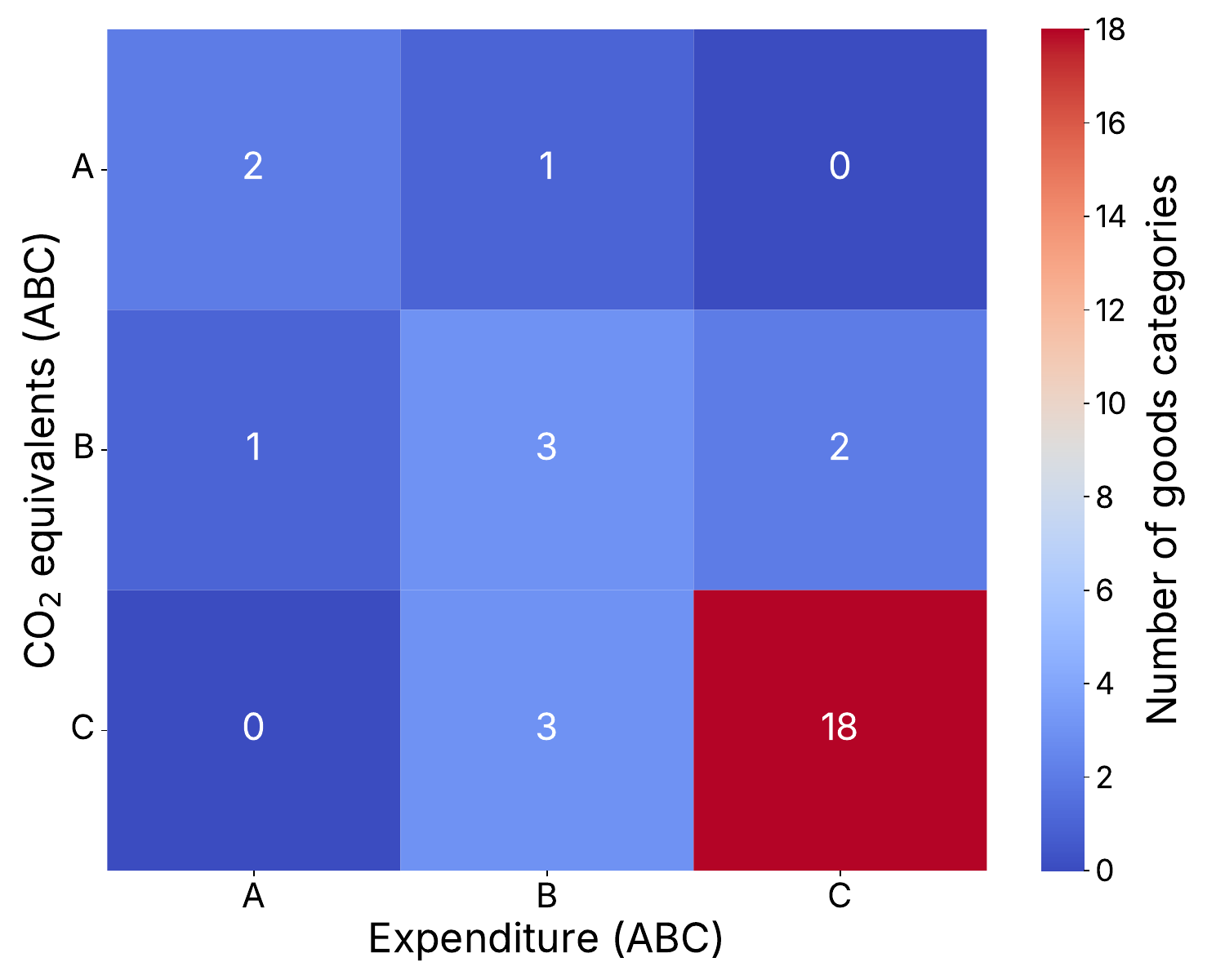}\hfill
    \includegraphics[width=0.38\textwidth]{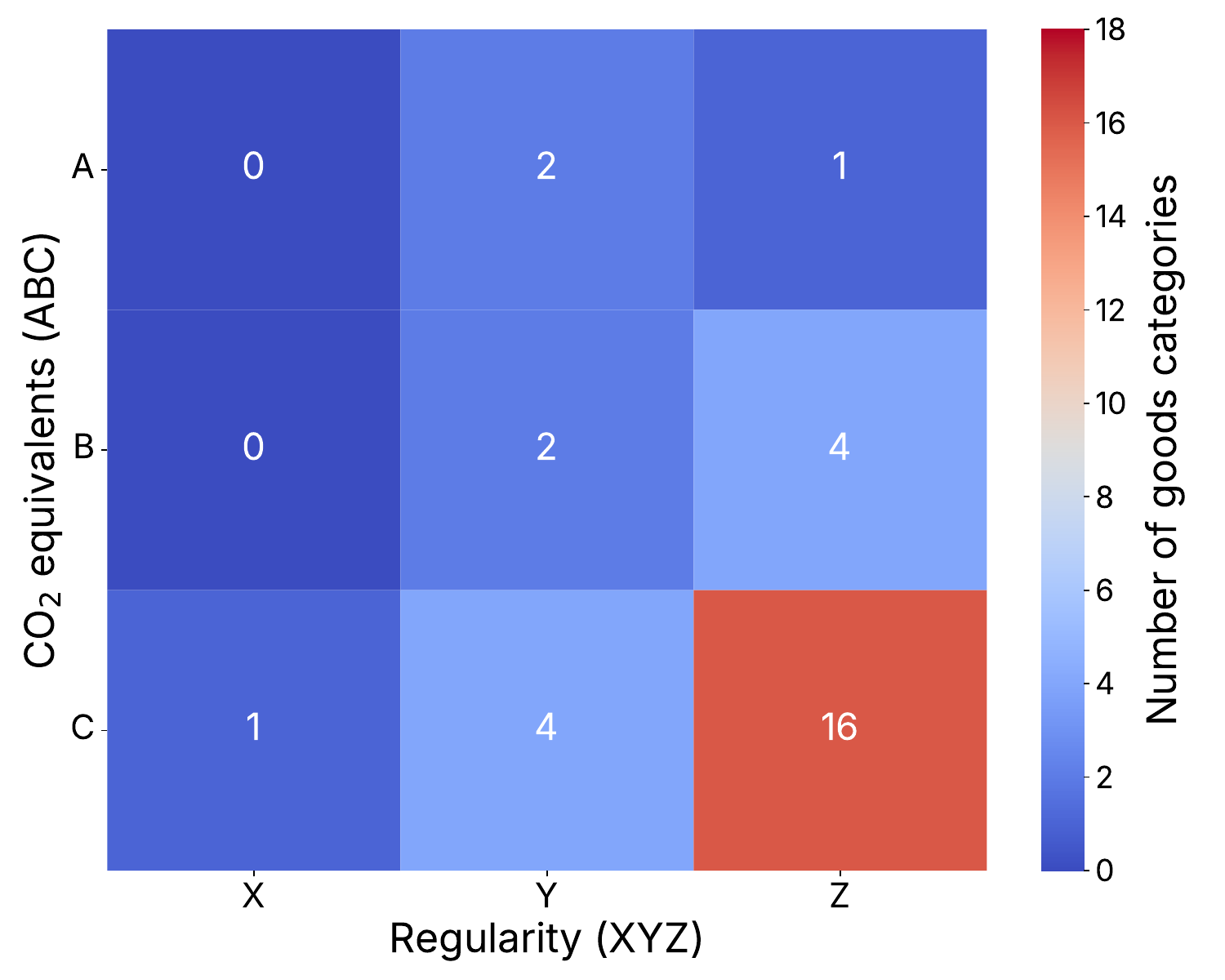}
    \caption{\small Municipality B, durable goods, 2018-2022. Left: number of goods categories per ABC class of CO$_2$ equivalents (rows) and ABC class of expenditures (columns). Right: number of goods categories per ABC class of CO$_2$ equivalents (rows) and XYZ class of regularity (columns).}
    \label{fig:HM_B_G}
\end{figure*}

\begin{figure*}[!t]
    \centering
    \includegraphics[width=0.38\textwidth]{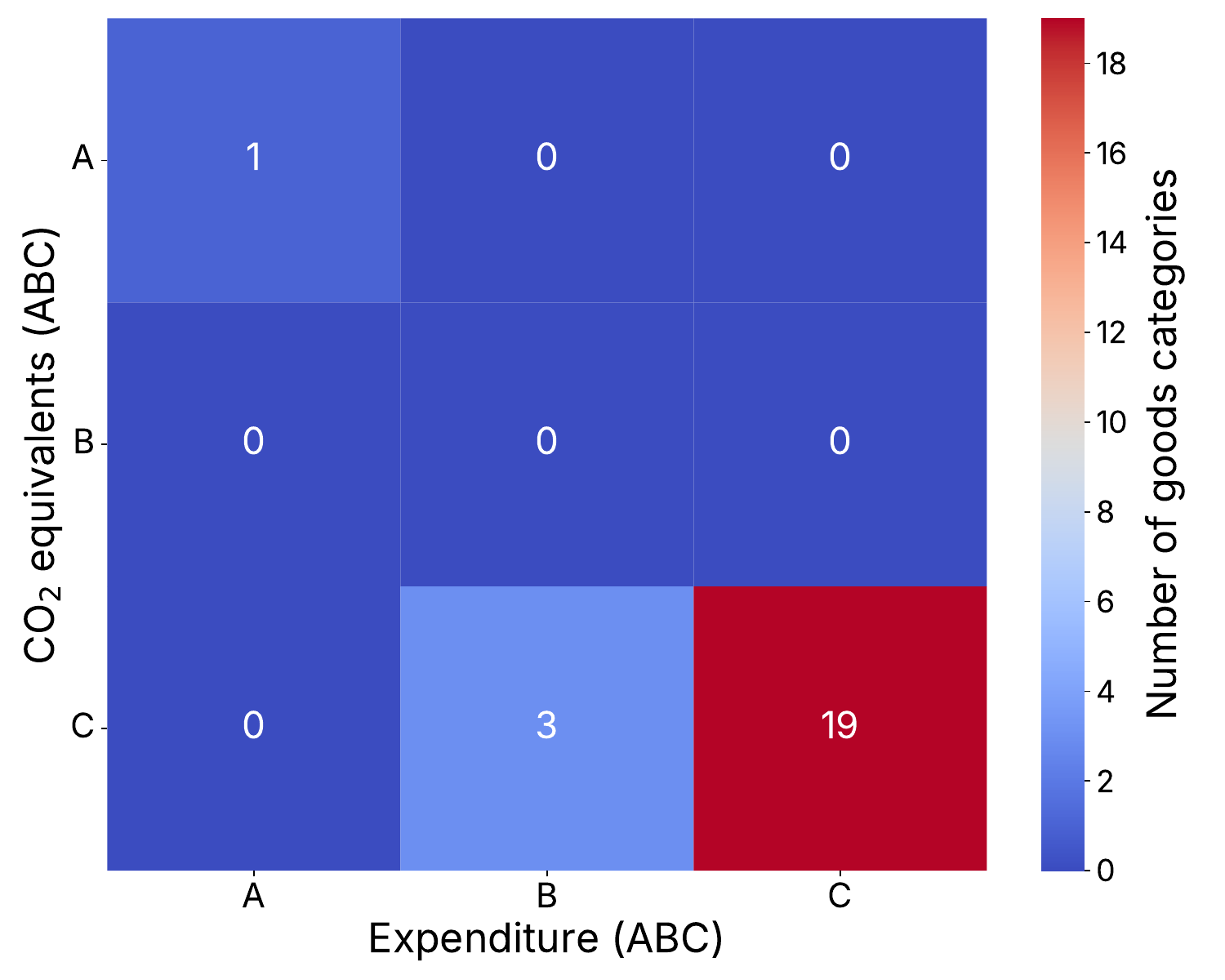}\hfill
    \includegraphics[width=0.38\textwidth]{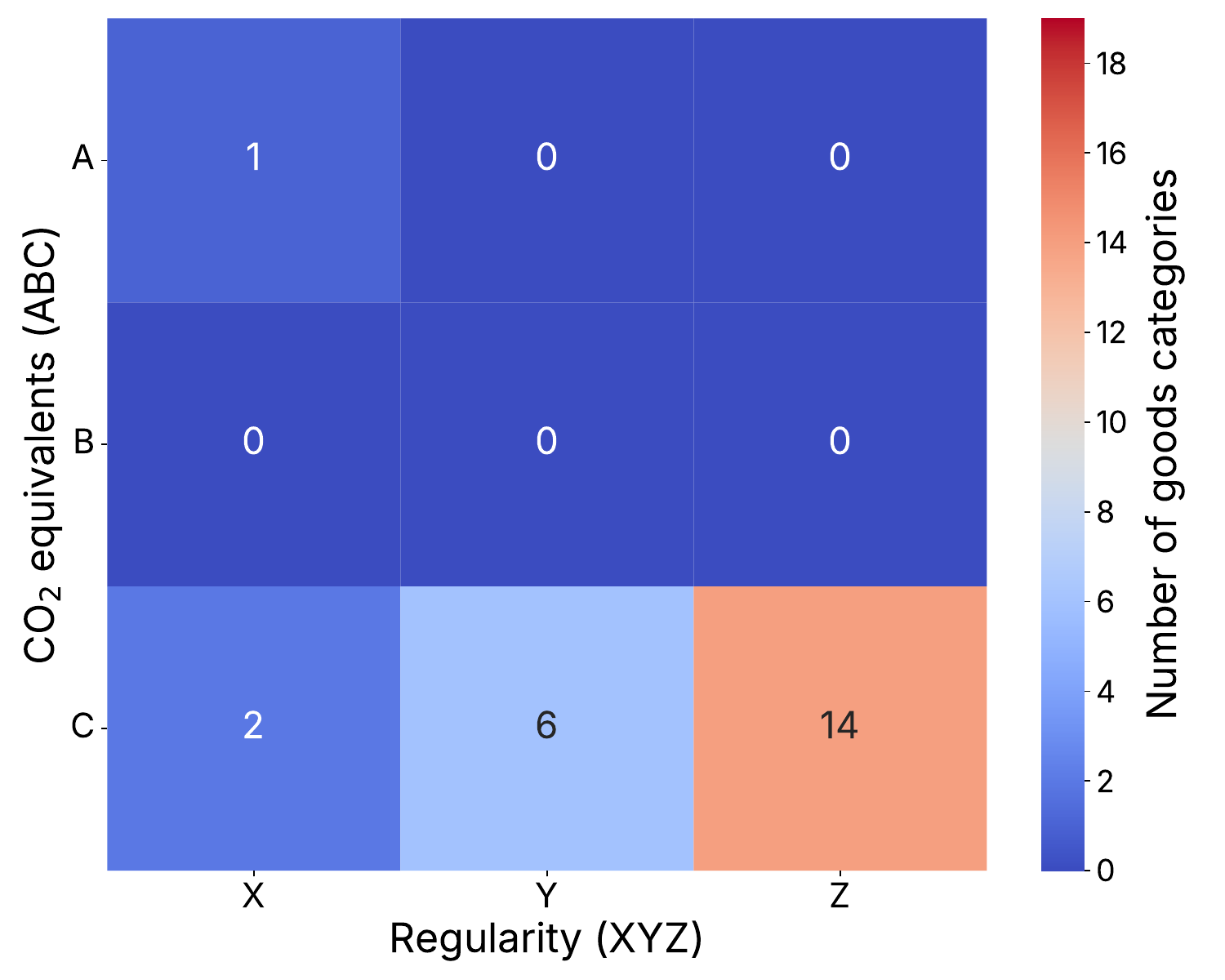}
    \caption{\small Municipality B, consumables, 2018-2022. Left: number of goods categories per ABC class of CO$_2$ equivalents (rows) and ABC class of expenditures (columns). Right: number of goods categories per ABC class of CO$_2$ equivalents (rows) and XYZ class of regularity (columns).}
    \label{fig:HM_B_V}
\end{figure*}

\textbf{Municipality B:}\\

\begin{itemize}
    \item \textbf{Durable goods:}\\
The 30 categories of durable goods cause about 19.7~t CO$_2$e. Snow chains (about 22\%, 4.4~t
CO$_2$e), water meters (about 19\%, 3.7~t CO$_2$e) and signs (about 11\%, 2.1~t CO$_2$e) form CO$_2$
class A and together cause about 52\% of the group's CO$_2$ equivalents with about 41\% of its
expenditure (Figure~\ref{fig:HM_B_G}). Snow chains and water meters are in expenditure class A and
regularity class Y; signs are in expenditure class B and are bought irregularly (regularity class Z).
The top right corner of the left heatmap holds hoses (about 7\%, 1.3~t CO$_2$e) and shelves (about
5\%, 0.9~t CO$_2$e), both in CO$_2$ class B and expenditure class C. Together they cause about 11\% of
the group's CO$_2$ equivalents with 3\% of its expenditure. The top left corner of the right heatmap
is empty: no category with high emissions is bought regularly. Two further categories of CO$_2$ class
B are notable: tires (about 7\%, 1.4~t CO$_2$e, expenditure class B, regularity class Z) and the
protective clothing of the fire brigade (jackets, about 4\%, 0.8~t CO$_2$e), which is in expenditure
class A.\\

\item \textbf{Consumables:}\\
The 23 categories of consumables cause about 104.9~t CO$_2$e. De-icing salt (about 83\%, 87.0~t
CO$_2$e) is the only category in CO$_2$ class A (Figure~\ref{fig:HM_B_V}). It is also in expenditure
class A and regularity class X and is therefore the only category in the top left corner of the right
heatmap. Since de-icing salt alone causes more than 80.9\% of the group's CO$_2$ equivalents, CO$_2$
class B is empty and all other categories are in CO$_2$ class C. Both corners of interest of the left
heatmap are empty.
\end{itemize}

Across the four groups, cheap goods with high emissions (top right corner of the left heatmap) occur
only among the durable goods: shelves, rechargeable batteries and barriers in municipality A and hoses
and shelves in municipality B. Goods with high emissions that are bought regularly (top left corner of
the right heatmap) are flocculants and de-icing salt among the consumables of municipality A,
de-icing salt in municipality B, and water meters, signs and rechargeable batteries among the durable
goods of municipality A.

\subsection{Sensitivity to emission factors and prices}\label{sec:sens}

Table~\ref{tab:sens} gives the result of the low and the high run. The totals of the groups differ
between the two runs by a factor of about 2.5 (durable goods of municipality B, 11 to 27~t CO$_2$e) to
12 (consumables of municipality A, 72 to 891~t CO$_2$e). The large factor for the consumables of
municipality A results from its two dominant categories: the factors of de-icing salt and flocculants
differ by a factor of 6 and 7.5 between the ends of their ranges, and their masses are derived from
prices, which change by a further factor of 2.25 between the two runs. The categories of CO$_2$ class
A are stable. Water meters and manhole covers in municipality A, water meters and snow chains in
municipality B and de-icing salt and flocculants among the consumables of municipality A remain in
CO$_2$ class A in all runs, as does de-icing salt in municipality B. Signs leave CO$_2$ class A in the
low run in both municipalities; in municipality B, hoses move into CO$_2$ class A in the low run and
tires in the high run. The corners of interest change little. In the top right corner of the left
heatmap, shelves leave it in municipality B in the low run, rechargeable batteries enter it in
municipality B in the high run, and brochures enter it among the consumables of municipality A in the
low run. In the top left corner of the right heatmap, garbage bags enter it in municipality B in the low run. In the bottom left corner of the left
heatmap, the protective clothing of the fire brigade in municipality B enters it in the low run. The
regularity class of the largest category of each group is the same in all runs. The results should
therefore be read as a ranking with uncertainty and not as an accurate inventory.

\begin{table*}[!t]
\centering
\small
\caption{Share of the estimated CO$_2$ equivalents and ABC/XYZ class (CO$_2$ share in \%, class A/B/C, regularity X/Y/Z) of the largest categories per group and run. Reference: reference emission factors and prices; low/high: lower/upper end of the plausible range of the factors, combined with prices per kilogram 1.5 times higher/lower for masses derived from prices. WM water meters, S signs, MC manhole covers, L lamps, SC snow chains, H hoses, FL flocculants, DS de-icing salt, GR grit, BR brochures and flyers, PL plants and potting soil, GB garbage bags.}
\label{tab:sens}
\setlength{\tabcolsep}{3pt}
\begin{tabular}{p{2.1cm}p{2.6cm}p{2.6cm}p{2.6cm}}
\hline
Group & Reference & Low run & High run \\
\hline
A, durable (total t CO$_2$e) & (40) WM 22 A/X, S 19 A/X, MC 16 A/Y & (18) WM 29 A/X, MC 23 A/Y, L 7 B/Y & (68) WM 25 A/X, S 17 A/X, MC 14 A/Y \\
B, durable & (20) SC 22 A/Y, WM 19 A/Y, S 11 A/Z & (11) WM 29 A/Y, SC 18 A/Y, H 9 A/Z & (27) WM 20 A/Y, SC 20 A/Y, S 9 A/Z \\
A, consumables & (280) FL 42 A/X, DS 39 A/X, GR 5 C/X & (72) DS 47 A/X, FL 28 A/X, BR 6 B/Y & (891) DS 50 A/X, FL 36 A/X, PL 6 C/X \\
B, consumables & (105) DS 83 A/X, GR 6 C/X, GB 5 C/X & (50) DS 81 A/X, GB 7 B/X, GR 5 C/X & (255) DS 91 A/X, GB 3 C/X, GR 2 C/X \\
\hline
\end{tabular}
\end{table*}

\section{Discussion}\label{sec:discussion}

This paper combined ABC and XYZ analyses on the estimated CO$_2$ equivalents of the purchase records
of two municipalities. In both, the estimated emissions of the classified goods are concentrated in a
few categories, and the classes of expenditure and regularity sort these categories into groups that
call for different actions.

\subsection{Implications for municipal procurement}

The goods with high emissions that are bought every year offer the quickest lever, because every
tender or order is a chance to act and a change takes effect within a year. In municipality A, these
are de-icing salt and flocculants among the consumables and water meters, signs and
rechargeable batteries among the durable goods; in municipality B, it is de-icing salt. For de-icing salt, the lever is the amount spread, which depends on the winter service. For flocculants,
the type of product matters: the factor differs by a factor of 7.5 between iron(III) chloride and an
organic polymer, so the product type can be part of the specification. For water meters, it should be
checked whether the bookings stem from the replacement of defective meters or from the replacement of
functional meters at fixed intervals; in the second case, longer use or refurbishment reduces the
number of new meters. Signs are made of aluminium, which has the highest factor of the main
categories, so reusing sign plates and posts reduces the purchase of new ones.

Other goods with high emissions are bought irregularly, such as manhole covers in municipality A and
snow chains, signs and tires in municipality B. For them, the next large purchase can be planned in
advance, for example with requirements on recycled content or durability in the tender. The cheap
goods with high emissions, shelves, rechargeable batteries and barriers in municipality A and hoses
and shelves in municipality B, cause about 17\% and 11\% of the CO$_2$ equivalents of the durable goods
with about 6\% and 3\% of their expenditure. Changing these purchases, for example to more durable or
reused products, has little effect on the budget and can be decided by the department that buys them,
so a reduction is easiest to achieve here. Plants and potting soil in municipality A, by contrast,
belong to the highest expenditure class but cause few emissions. Priorities based on expenditure alone
would point to such goods, while the combination of both analyses points to the goods above.

The classes rest on masses that are mostly derived from prices, because the ledgers do not record
quantities. Recording the quantity and the product type at the time of booking, and using consistent
product names, would make the analysis more reliable and less laborious. The approach itself only
needs the booking text and the amount and can therefore be applied by other municipalities with the
same data.

\subsection{Limitations}\label{sec:threats}

\textbf{Emission factors.} The CO$_2$ equivalents are estimated and not measured. The factors are
average values of generic ecoinvent activities and do not reflect the age, origin or production method
of individual products, nor local transport routes. The factors of composite goods such as water
meters, lamps or tires rest on assumed compositions, and the type of flocculant is assumed. The plausible
ranges of the factors differ between their lower and upper ends by a factor of 6 for de-icing salt and
7.5 for flocculants, and by much more for some smaller categories such as plants.

\textbf{Masses.} Most masses are derived from prices per kilogram, either in the published data sets
or in the analysis. The plausible ranges rest on one to nine shop products per category with retail or
list prices, while municipalities may pay less; the ranges detect clear errors but leave the masses
within a range uncertain. The ranges of 21 small categories are estimated without a confirmed product;
together they cause less than 1\% of the CO$_2$ equivalents of any group, so they do not affect the
classes. Weights per item, such as 450~g for a water meter, are assumptions.

\textbf{Excluded bookings.} Bookings that list several goods or have no goods category with an emission
factor are not part of the analysis. They account for 56\% (municipality A) and 44\% (municipality B) of the expenditure for durable
goods and consumables. The analysis therefore underestimates the emissions, and categories whose purchases are often
booked together with other goods are ranked too low.

\textbf{Classes.} The analyses are based on 23 to 40 goods categories per group. With so few
categories, the classes are rough: a dominant category can fill CO$_2$ class A alone and leave CO$_2$ class B empty,
as with de-icing salt in municipality B. The XYZ classes rest on five annual values per category, and
the cut-off values of the ABC and XYZ analyses are conventions whose sensitivity has not been tested.

\subsection{Future work}\label{sec:future}

The approach can be developed further in several directions.

\begin{itemize}
\item \textbf{Emission factors and masses.} Product-specific data sets and documented weights for
individual articles would replace generic activities and price-based masses, starting with the
categories that carry the most emissions.
\item \textbf{Quantities.} Delivery notes or the recording of quantity and product type at the time of
booking would replace the price-based masses of the consumables.
\item \textbf{Coverage.} An expenditure-based estimate for bookings without a mass and a split of
bookings that list several goods would include more of the expenditure.
\item \textbf{Goods categories.} A standardised vocabulary for the categories, such as the Common
Procurement Vocabulary of the European Union, and a more automated allocation would improve the
comparability between municipalities.
\item \textbf{Services.} Services are not covered and could be added with expenditure-based factors.
\item \textbf{Validation and uncertainty.} The classes could be validated against independent estimates,
the sensitivity to the cut-off values could be analysed, and a systematic uncertainty analysis could
sample the factors and prices.
\item \textbf{Availability.} Data and code are available via public repositories.
\end{itemize}

\section{Conclusion}\label{sec:conclusion}

The presented approach shows how ABC and XYZ analyses can be applied to the estimated CO$_2$
equivalents of municipal purchase records. Inconsistent product names, missing quantities and the
determination of CO$_2$ values were the main difficulties. They underline the need for standardised
nomenclature, improved data collection procedures and practical tools and methods for climate-conscious
procurement.

Dealing with a significant volume of data required extensive use of various tools, both existing
ones such as the life cycle inventory database ecoinvent and tools
written in Python, explicitly tailored to this project. These project-specific tools were used to
streamline the processing of procurement tables, consolidate products with slight name changes,
evaluate products in groups and allow for the selection of specific timeframes for analysis.

The reported expenses for goods in the period 2018-2022 show a typical long-tail distribution. For
Municipality A, 90\% of the 7,326 expenses are between EUR 10 and EUR 1000. For
Municipality B, the distribution is similar: 89\% of the 1,801 expenses are within these two
orders of magnitude.

The ABC and XYZ analyses cover 44.4\% of the expenditure for durable goods and consumables in
municipality A and 55.8\% in municipality B. Related to all expenses, the share is lower, because the
fuels and operating fluids (15.1\% and 18.0\% of all expenses) are not part of the analysis; if they were included, CO$_2$
values would be available for 52.8\% and 63.8\% of all expenses. Within the classified goods, the estimated emissions are concentrated in a few categories. In
both municipalities, de-icing salt is bought regularly and has high emissions, as are flocculants in
municipality A. These goods offer the largest reductions, and every annual tender is a chance to act.
Water meters and signs in municipality A and snow chains, water meters and signs in municipality B
dominate the durable goods; here, longer use and planned replacement are the levers. Shelves,
rechargeable batteries, barriers and hoses are cheap but cause a notable share of the emissions of the
durable goods, so changing them costs little.

From the perspective of sustainability research, the transformation of procurement strategies in
public institutions requires the establishment of uniform data bases. Consistent and comparable data
structures offer significant advantages, especially for smaller municipalities that do not fall under
the category of big cities. In the context of the KEM/KLAR! model region, the advantages are manifold.
First, collecting data together allows information to be pooled so that CO$_2$-related insights
can be aggregated. Secondly, on the basis of this aggregated data, collaborative strategies for
working with suppliers and vendors can be developed. Thirdly, joint efforts in data collection
and analysis serve to strengthen the position of these municipalities in their interactions with the
business sector, particularly when it comes to promoting regional procurement and capitalising on
economies of scale, among other advantages.

This project highlighted the central role of information technology in designing and ensuring the
uniformity of data structures. Without a uniform data base, an effective and impactful shift towards
a radical reduction in CO$_2$ emissions related to public procurement seems unthinkable. In order to
develop sustainable procurement strategies, it is therefore strongly recommended that KEM/KLAR! regions
work with experts in the field to build a robust and mutually viable data structure. This structure
should include not only quantities and prices, but also information about CO$_2$ emissions and
product life. Such an initiative will undoubtedly contribute to the promotion of environmentally
sound procurement practices and the broader objectives of sustainability.

While this study mainly looked at CO$_2$ emissions, other sustainability aspects such as
biodiversity and pollution also influence procurement decisions and should not be overlooked.
Transportation and storage continue to contribute to emissions, especially when regulatory
requirements restrict the use of locally available, more sustainable alternatives. Given the growing
financial impact of CO$_2$ emissions within supply chains, optimising procurement strategies not
only offers environmental benefits, but also potential cost savings for municipalities.

Follow-up work based on the project results could include the application of the developed tools and
methods to new data, yielding new knowledge by comparing a range of different sized municipalities in
an area. Future research could also include a targeted search for alternative products within the
identified areas and an assessment of the development potential for goods groups.

\section*{Code and data availability}
The source code and data processing scripts for this study are available at GitHub
(\url{https://github.com/smartgrids-aau/Greenprocure-Austria-Analyzer}) \citep{greenprocure_analyzer}; the procurement data are
published in a separate repository
(\url{https://github.com/smartgrids-aau/Greenprocure-Austria-Dataset}) \citep{greenprocure_dataset}. After acceptance, the final
version of the code will be permanently archived on Zenodo with a registered DOI.

\section*{Funding}
This research did not receive any specific grant from funding agencies in the public, commercial, or
not-for-profit sectors.

\section*{CRediT authorship contribution statement}
\textbf{Robert Sposato:} Conceptualization, Methodology, Software, Formal analysis, Visualization, Writing \textendash{} review \& editing.\\
\textbf{Wilfried Elmenreich:} Conceptualization, Project administration, Writing \textendash{} original draft, Writing \textendash{} review \& editing.\\
\textbf{Anja Adamitsch:} Data curation, Writing \textendash{} original draft.\\
\textbf{Stefan Hohnwald:} Software, Formal analysis, Visualization.\\
\textbf{Michael Has:} Methodology, Writing \textendash{} review \& editing.\\
\textbf{Renate H{\"u}bner:} Conceptualization, Writing \textendash{} review \& editing.

\section*{Declaration of generative AI and AI-assisted technologies in the manuscript preparation process}

During the preparation of this work, the authors used Claude (Anthropic, via Claude Code) for an
adversarial review of the manuscript, for proofreading and revising the text, and for correcting and
repeating the analysis code. The authors reviewed and edited all results and took full
responsibility for the content of the publication. The ideas and conclusions expressed in this paper are the authors' own.

\section*{Acknowledgements}
This work was carried out as a cooperation project with the Climate and Energy Model Region and
Climate Change Adaptation Model Region (KEM/KLAR!) Carnica Rosental. We thank the staff of the two
participating municipalities and the coordinator of the KEM/KLAR! region for providing the data and
answering our questions.

\end{document}